\documentclass[twocolumn,final,aps,prb,showpacs,superscriptaddress,amsmath,amssymb,amsfonts,floatfix]{revtex4-2}
\usepackage{epsfig}
\usepackage[dvipsnames,usenames]{color}
\usepackage{xcolor}
\usepackage{tcolorbox}
\usepackage{amsmath}
\usepackage{comment}
\usepackage{array}
\usepackage{multirow}
\usepackage{tabularx}
\usepackage{float}
\usepackage[colorlinks=true,bookmarks=true, pdfborder={0 0 0},linkcolor=blue,urlcolor=blue,     breaklinks=true,bookmarksnumbered=true]{hyperref}
\usepackage[title]{appendix}
\usepackage[normalem]{ulem}
\usepackage{orcidlink}

\begin{document}
\title{Emergence of a superconducting $T_c$ plateau in imbalanced trilayer Hubbard model}
\author{Xingfu Cai}
\affiliation{Institute for Quantum Science, School of Physical Science and Technology, \\ Soochow University, Suzhou 215006, China}

\author{Xun Liu\,\orcidlink{0009-0000-4906-3078}}
\affiliation{Institute for Quantum Science, School of Physical Science and Technology, \\ Soochow University, Suzhou 215006, China}

\author{Mi Jiang\,\orcidlink{0000-0002-9500-202X}}
\affiliation{Institute for Quantum Science, School of Physical Science and Technology, \\ Soochow University, Suzhou 215006, China}
\affiliation{State Key Laboratory of Surface Physics and Department of Physics, Fudan University, Shanghai 200433, P. R. China}
\affiliation{National Laboratory of Solid State Microstructures, Nanjing
University, Nanjing 210093, China}

\begin{abstract}
In the Bi$_2$Sr$_2$Ca$_2$Cu$_3$O$_{10+\delta}$ cuprate, the superconducting (SC) transition temperature $T_c$ forms a plateau extending from optimal doping to the overdoped regime, rather than a generic dome in cuprates. Motivated by this anomaly, we study the imbalanced trilayer Hubbard model at a series of average hole-doping levels using dynamical cluster quantum Monte Carlo calculations, focusing on how $T_c$ depends on the hole distribution between the underdoped inner layer (IL) and the overdoped outer layers (OL). We find a $T_c$ plateau in a wide average hole doping regime $\delta_\mathrm{avg} = 0.1$ to 0.175 and the interplay between the IL and the OL enhances the SC instability dominantly hosted in the IL. Our results not only identify that the hole distribution between the IL and the OL could be a key ingredient for the $T_c$ plateau, but also provide a possible route to realize higher $T_c$ in other multilayer cuprate superconductors via delicate tuning of hole distribution among layers.
\end{abstract}

\maketitle

\textbf{\textit{Introduction.}}
Cuprate superconductors have attracted intensive research interest since their
discovery~\cite{cuprates,Lee}, and among them multilayer cuprates with the high superconducting (SC) critical temperature~$T_c$ are of particular
interest~\cite{Mukuda}. Specifically, trilayer cuprates such as
$\mathrm{Bi_2Sr_2Ca_2Cu_3O_{10+\delta}}$ (Bi-2223, $T_c\sim$110 K)~\cite{Maeda1988,ZhouXJ},
$\mathrm{HgBa_2Ca_2Cu_3O_{8+\delta}}$ (Hg-1223, $\sim$134~K)~\cite{HgBaCaCuO},
$\mathrm{Tl_2Ba_2Ca_2Cu_3O_{10+\delta}}$ (Tl-2223, $\sim$125~K)~\cite{Sheng1988},
and $\mathrm{(Cu,C)Ba_2Ca_2Cu_3O_{9+\delta}}$ ((Cu,C)-1223, $\sim$120~K)~\cite{Kawashima1994}
all consist of three CuO$_2$ planes, namely one inner layer (IL) and two
symmetry-equivalent outer layers (OL), and exhibit the highest $T_c$ within their
respective homologous series~\cite{Mukuda}. Furthermore, the SC
gap on the underdoped IL has been found to be larger than that on the overdoped OL
in Hg-1223~\cite{Hg1223_Arxiv,WenHH}, while in Bi-2223 the SC gap on the OL is
smaller than its counterpart in Hg-1223~\cite{ZhouXJ,SZX_Bi,WYY,Hg1223_Arxiv}. In addition to the CuO$_2$-layer-number dependence of $T_c$ exhibited by cuprates, more interestingly, $T_c$ in Bi-2223 is nearly constant across the optimally doped and
overdoped regions~\cite{BiSrCaCuO2,BiSrCaCuO,BiSrCaCuO3,piriou,ZhouXJ}, which contrasts to Hg-1223 whose $T_c$ can be suppressed to 97~K by heavy overdoping~\cite{fujinami}.


\begin{figure}
\psfig{figure=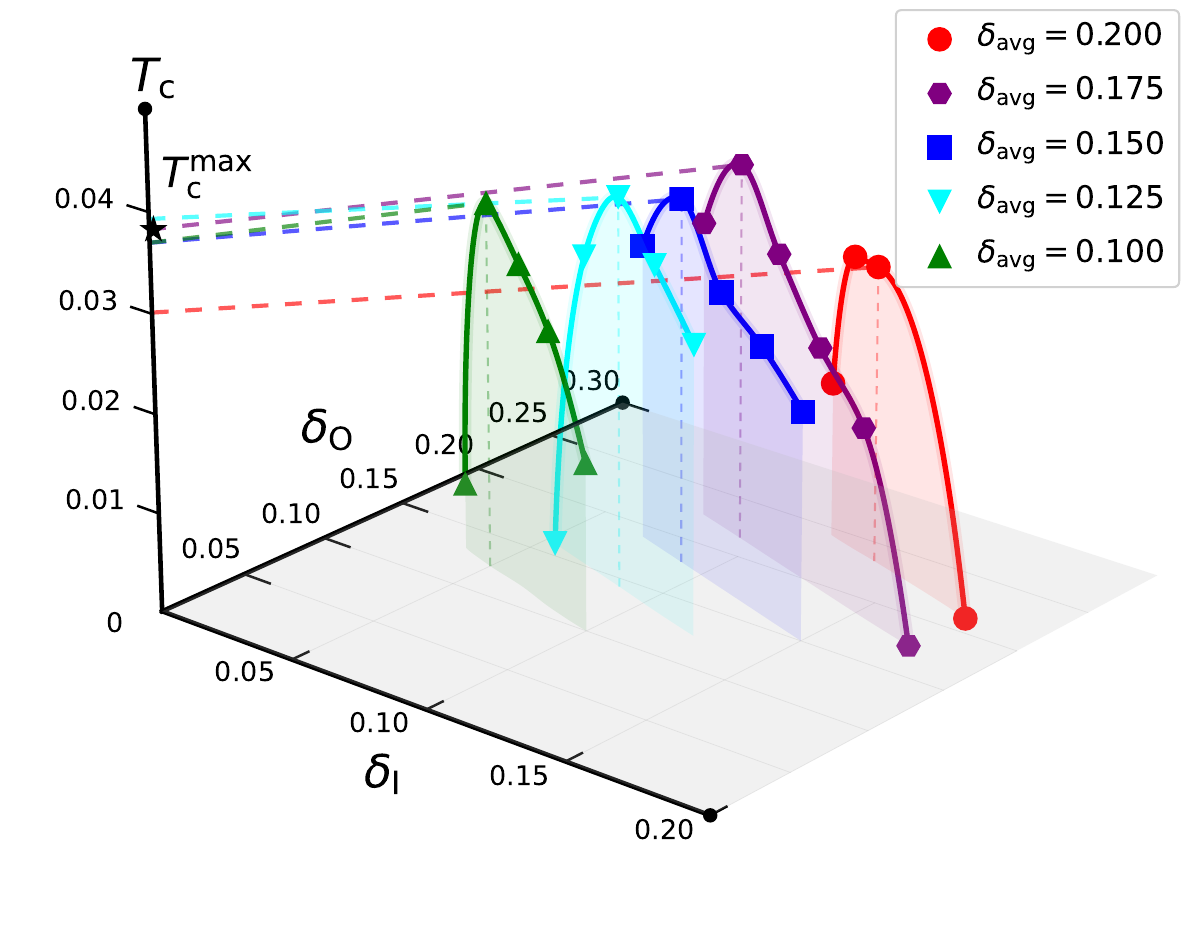,width=.48\textwidth, clip}
\caption{Hole-distribution ($\delta_I$,$\delta_O$) dependence of superconducting critical temperature $T_c$ versus the average hole doping $\delta_{\mathrm{avg}} = 0.1$, 0.125, 0.15, 0.175, and 0.2 for the imbalanced trilayer Hubbard model. The dashed lines with star point mark the optimal $T^{max}_c$, which exhibits a plateau within a range of $\delta_{\mathrm{avg}}$.}
\label{phase}
\end{figure}

However, the mechanism underlying the formation of the $T_c$ plateau in the trilayer cuprate Bi-2223 remains unclear. A composite picture has been proposed~\cite{Kivelson,Kivelson2,Maier2008,Dror,Maier2022}, in which the large pairing scale is derived from the underdoped layer while the large phase stiffness arises mainly from the optimally or overdoped component. This picture accounts for both the highest $T_c$ in trilayer cuprates and the $T_c$ plateau. The latter arises because the charge carrier may be mostly doped into the OLs while the IL remains at the underdoped level~\cite{BiSrCaCuO,Liang2004,ZhouXJ}, so that a sufficiently large superfluid density can be obtained in the OLs before the IL is doped high enough to reduce the SC gap. Recent work using angle-resolved photoemission spectroscopy and scanning tunneling microscopy, however, found that the SC gaps of both layers decrease with doping while $T_c$ remains almost unchanged so that $T_c$ is seemingly set by the largest gap, with the IL and OL effective gaps dominating in turn over different doping ranges and thus complementing each other to keep $T_c$ nearly constant from optimal doping to overdoping~\cite{WYY}. Meanwhile, the interlayer coupling can enhance the pairing scale in the OLs from the proximity effect~\cite{Maier2008}. Another study with time- and angle-resolved photoemission spectroscopy~\cite{smit} showed that the proximity between the OL and IL increases the coherence of the IL, as well as the pairing gap of the OL. Theoretically, as presented in our previous work~\cite{lxtrilayer}, the simple imbalanced trilayer Hubbard model hosts a higher $T_c$ than the single-layer (SL) one, and the $d$-wave pairing is dominantly hosted by the IL, matching with the idea that the high $T_c$ originates from the large SC gap in the IL protected from disorder in the OL~\cite{IP_dominant} and qualitatively consistent with the recent experiment~\cite{pengrui}. To our knowledge, no dedicated numerical study has yet directly reproduced the overdoped $T_c$ plateau of trilayer cuprates, despite of some previous calculations, such as those using the two-particle self-consistent approach (TPSC)~\cite{tperp2}, density functional theory combined with cluster dynamical mean-field theory (DFT+cDMFT)~\cite{Abinitio}, and variational quantum Monte Carlo (VMC) with neural-network wave functions~\cite{VQC}.

\begin{figure}[t]
\psfig{figure=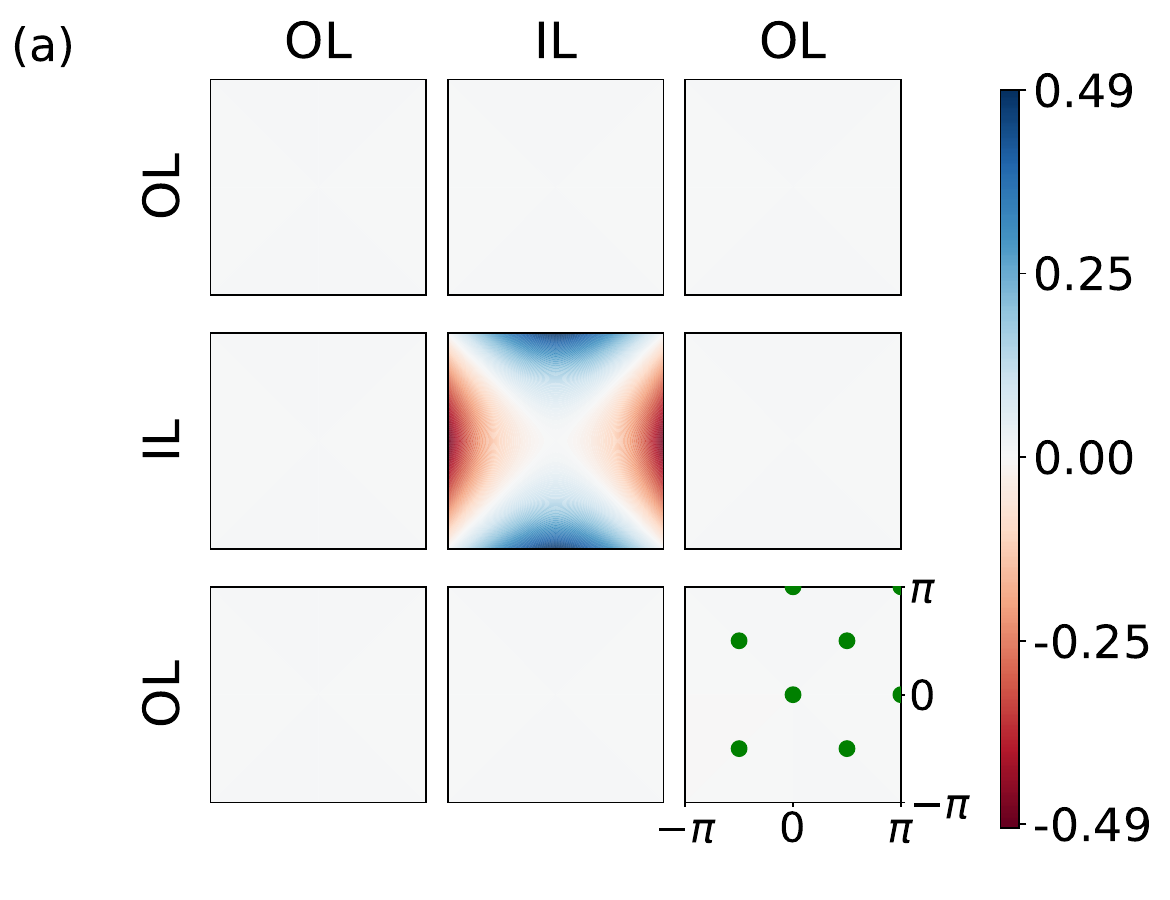,width=0.48\textwidth,clip}
\psfig{figure=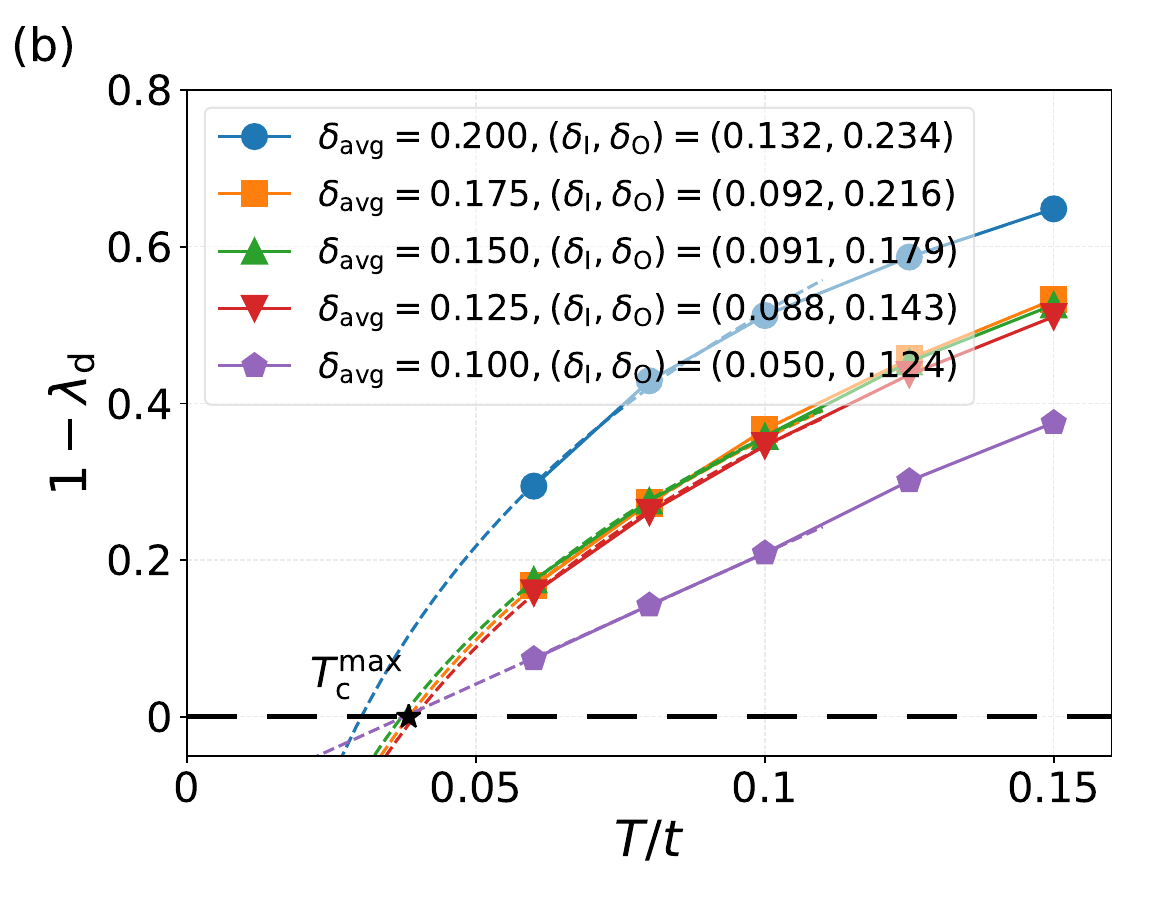,width=0.48\textwidth,clip}
\caption{(a) The characteristic eigenvector at $\delta_{\mathrm{avg}}=0.125$ and the lowest temperature $T/t=0.06$, showing that the $d$-wave pairing resides dominantly on the IL. The green dots mark the momentum points $\mathbf{K}$ of the $N_c = 8$ DCA cluster in each layer. (b) Optimal $T^{max}_c$ extrapolated from the temperature-dependent eigenvalues $1-\lambda_d$ for each $\delta_{\mathrm{avg}}$ with the legend indicating the hole distribution. The star point marks the optimal $T^{max}_c$.}
\label{BSE}
\end{figure}

In this work, we systematically investigate the hole-doped imbalanced trilayer model with large-scale dynamical cluster quantum Monte Carlo simulations to examine the $T_c$ plateau observed in the cuprate Bi-2223. Our results show that SC instability in this plateau is dominated by the IL, while the presence of the overdoped OL not only yields a higher $T_c$ in the trilayer model than its single-layer counterpart, but also its cooperation with the IL is essential to the emergence of the $T_c$ plateau.

\textbf{\textit{Model and Methods.}}
Following our previous work~\cite{lxtrilayer}, the imbalanced trilayer Hubbard model on a two-dimensional square lattice reads as
\begin{align}
\hat{H}= & -\sum_{ij\sigma l}t_{ij}c^\dagger_{i\sigma l}c_{j\sigma l} -t_\perp\sum_{i\sigma, l=1,3} c^\dagger_{i\sigma 2}c_{i\sigma l}+\mathrm{H.c.} \notag\\
         & +U\sum_{i,m}n_{il\uparrow}n_{il\downarrow}+e_I\sum_{i\sigma }n_{i\sigma 2}-\mu\sum_{i\sigma l}n_{i\sigma l} \notag
\end{align}
where $c^\dagger_{i\sigma l}$ ($c_{i\sigma l}$) creates (annihilates) an electron with spin $\sigma=\uparrow,\downarrow$ at site $i$ of layer $l$, with $l=1,3$ for the OLs and $l=2$ for the IL. The intralayer hopping $t_{ij}$ contains the nearest-neighbor hopping $t$ and the next-nearest-neighbor hopping $t'$. The average hole doping of the whole system $\delta_\mathrm{avg}$, is tuned by the chemical potential $\mu$, while an extra site energy $e_I$ on the IL is used to adjust the hole distribution between the IL ($\delta_I$) and the OL ($\delta_O$). The interlayer hopping and the on-site Coulomb interaction are denoted by $t_\perp$ and $U$, respectively. Throughout this work, we set the nearest-neighbor hopping $t=1$ as the energy unit and take the next-nearest-neighbor hopping $t'=-0.15t$ and $U=7t$ \cite{WuWei2018, Aw, lxtrilayer}. Moreover, we adopt $t_\perp=0.1t$ as a representative value to model trilayer cuprates \cite{ZhouXJ, WenHH, tperp1, tperp2, smit}. The model is solved using dynamical cluster approximation (DCA) with CT-QMC cluster solver \cite{Hettler98,Maier05,code,GullCTAUX} on a $N_c=24(=8\times3$) cluster. The SC properties are obtained by solving the Bethe-Salpeter equation (BSE) in the particle-particle channel~ \cite{Maier2006,scalapino2007numerical}. Further details on the DCA and BSE are presented in Secs.~I and II of supplementary material (SM)~\cite{SM}, respectively.


\textbf{\textit{$T_c$ plateau.}} 
Our main results are summarized in Fig.~\ref{phase}, which presents the SC critical temperature $T_c$ as a function of $\delta_I$ and $\delta_O$ at a series of average doping levels. 
The $T_c$ is obtained by extrapolating the temperature-dependent eigenvalues $1-\lambda_d(T)$ logarithmically and/or linearly to the value of $T$ at which $1-\lambda_d(T_c)=0$. The eigenvalues follow from solving the Bethe-Salpeter equation (BSE) in the particle–particle channel~\cite{Maier2019,lxtrilayer}
\begin{align} \label{BSE}
-\frac{T}{N_c}\sum_{K'}\Gamma^{pp}(K,K')\bar{\chi}_0^{pp}(K')\phi_d(K') =\lambda_d(T)\phi_d(K) \notag
\end{align}
and further details are given in the SM~\cite{SM}. 

For each fixed $\delta_{\mathrm{avg}}$, e.g., $\delta_{\mathrm{avg}}=0.125$, the $T_c$ curve exhibits a dome-like dependence on the hole distribution ($\delta_I$, $\delta_O$) tuned by $e_I$. More importantly, the optimal $T^{max}_c$ for average doping from 0.1 to 0.175 remains almost constant, indicating a $T_c$ plateau. As a guide to the eye, the dashed lines mark the optimal $T^{max}_c$ at each $\delta_{\mathrm{avg}}$.

The representative eigenvector $\phi_d(K)$ at $\delta_{\mathrm{avg}}=0.125$, obtained at the lowest temperature accessible in our calculations, is shown in Fig.~\ref{BSE}(a), illustrating that the $d$-wave pairing resides dominantly on the IL. Meanwhile, the BSE eigenvalues for the optimal hole distribution ($\delta_I$, $\delta_O$) at each $\delta_{\mathrm{avg}}$ are displayed in Fig.~\ref{BSE}(b). For $\delta_{\mathrm{avg}}=0.1$, $T_c$ is obtained by linear extrapolation, owing to the suppression of the BCS logarithmic divergence in the pseudogap regime~\cite{Maier2016,lxtrilayer}, whereas a BCS-like logarithmic function is used for other $\delta_{\mathrm{avg}}$. As a result, nearly identical $T_c$ values are obtained by logarithmic extrapolation of the three almost coincident eigenvalue curves for $\delta_{\mathrm{avg}}=0.125$, 0.15, 0.175, and by linear extrapolation of the curve for $\delta_{\mathrm{avg}}=0.1$.

\begin{figure}
\psfig{figure=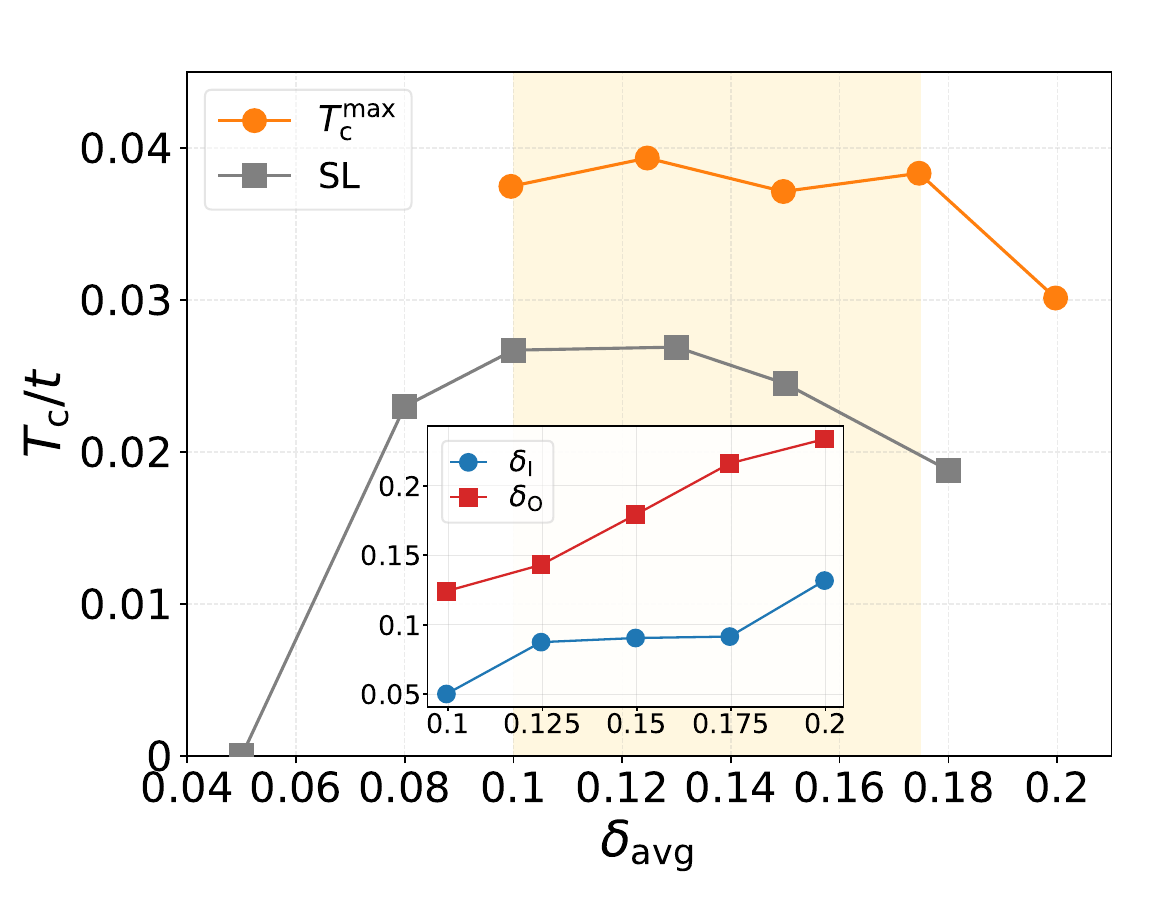,width=.48\textwidth,clip}
\caption{Comparison of the average doping dependence of the optimal $T_c^{\max}$ plateau (green solid line) and of the single-layer (SL) $T_c$ dome (gray dashed line). The orange shading indicates the doping range of the plateau.
The inset shows the optimal hole distribution ($\delta_I$, $\delta_O$) versus $\delta_\mathrm{avg}$.}
\label{Tc}
\end{figure}

As summarized in Fig.~\ref{Tc}, the optimal $T_c^{\max}$ depends only weakly on the average doping $\delta_\mathrm{avg}$ between 0.1 and 0.175, and it also lies above the $T_c$ dome of the single-layer Hubbard model. More discussion on the underdoped regime ($\delta_\mathrm{avg} < 0.1$) are given in the SM~\cite{SM}. The $T_c$ dome of single-layer model can be explained by the competition between a pairing strength that decreases with hole doping and a phase stiffness that increases with hole doping~\cite{dome}. However, the inset of Fig.~\ref{Tc} shows an interesting hole distribution within the doping range $\delta_\mathrm{avg}$ between 0.125 and 0.175 corresponding to $T_c$ plateau, where the hole carriers are preferentially doped into the OLs while $\delta_\mathrm{I}$ of the IL stays almost unchanged as $\delta_\mathrm{avg}$ increases. This is consistent with the experimental results~\cite{BiSrCaCuO,BiSrCaCuO2,ZhouXJ}, despite other work reporting that $\delta_\mathrm{I}$ can also increase weakly with $\delta_\mathrm{avg}$~\cite{ZhouXJ2,density}. 

Combining with  Fig.~\ref{phase}, the $\delta_\mathrm{avg}$ dependence of the optimal hole distribution suggests that the $T_c$ plateau, which is observed in the Bi-2223 cuprate but not in the other trilayer cuprates, may correspond to whether the optimal hole distribution can be realized in realistic cuprate compounds. Therefore, more delicate tuning of the hole distribution might be a possible route to realize higher $T_c$, especially in the overdoped regime, in multilayer cuprate superconductors.

\begin{figure}[t]
\psfig{figure=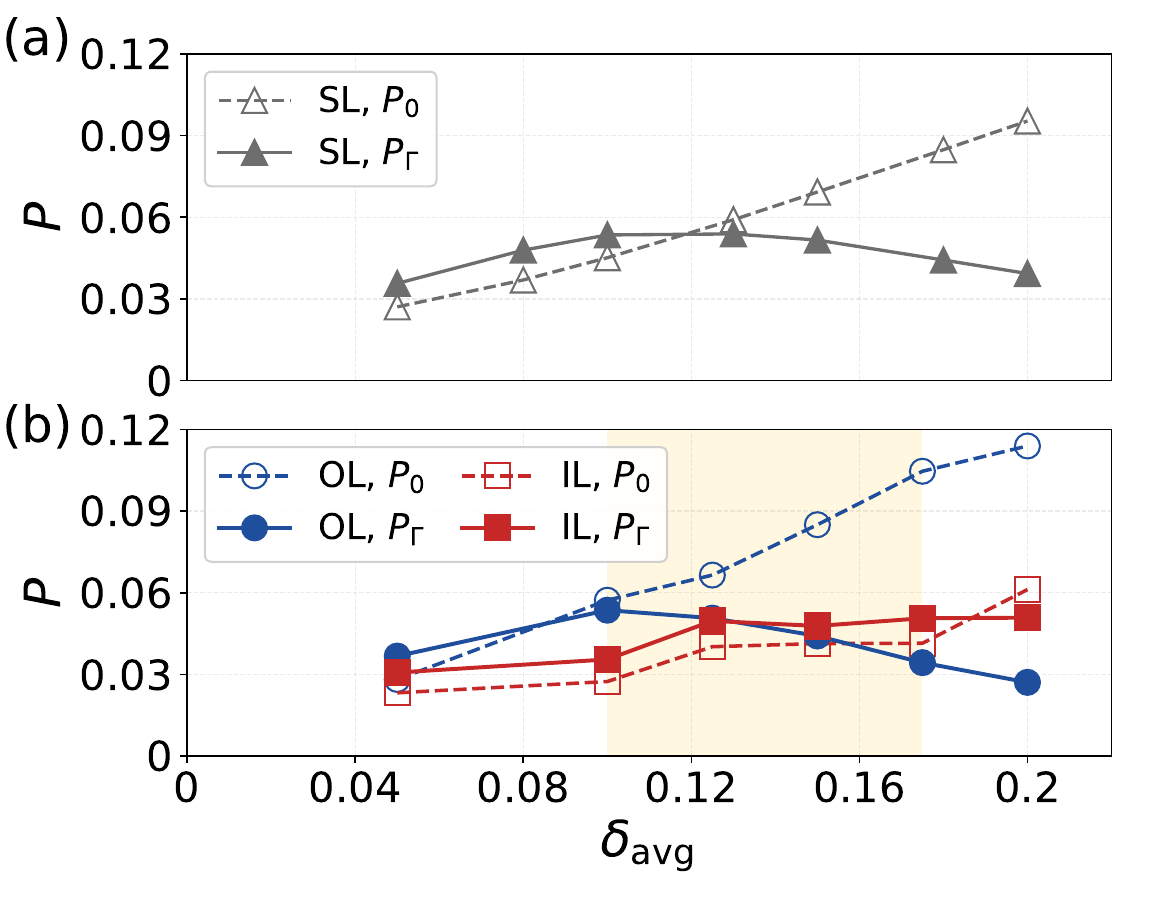,width=0.48\textwidth,clip}
\caption{Doping dependence of the noninteracting $P_0(T)$ (dashed lines) and interacting $P_\Gamma(T)$ (solid lines) parts of the $d$-wave pair-field susceptibility for the OL (blue) and the IL (red), evaluated with the optimal hole distribution at each $\delta_\mathrm{avg}$ at the lowest simulated temperature $T/t=0.06$, with gray lines (upper panel) indicating the single-layer (SL) model for comparison. }
\label{PT}
\end{figure}

\textbf{\textit{Interplay between OL and IL.}}
To account for the higher optimal $T_c$ in the trilayer than that in the single-layer model, the composite picture~\cite{Kivelson,Kivelson2,Maier2008,Dror,Maier2022} has provided insightful view of how interplay between IL and  the OL can enhance $T_c$. Aligning with this, our previous work~\cite{lxtrilayer} showed that, although $d$-wave pairing resides solely in the IL, the overdoped OL cannot be excluded as a contributor to the enhanced SC instability. Thus, we investigate the roles of the OL and the IL through the layer-resolved $d$-wave pair-field susceptibility
\begin{align}
P(T)=\frac{T^{2}}{N_{c}^{2}}\sum_{KK'll'}g_{d}(\mathbf{K})\,
\bar{G}^{pp}_{lll'l'}(K,K')\,g_{d}(\mathbf{K}'). \notag
\end{align}
Here $\bar{G}^{pp}_{lll'l'}(K,K')$ is the coarse-grained four-point two-particle Green's function obtained from the BSE, and $g_{d}(\mathbf{K})$ is the $d$-wave form factor. The total $P(T)$ can be separated into an interacting part $P_{\Gamma}(T)$ and a non-interacting part $P_{0}(T)$; further details are in the SM~\cite{SM}.

In Fig.~\ref{PT}, the interacting part $P_\Gamma$ of the single-layer model exhibits a dome-like dependence, similar to its $T_c$; whereas the non-interacting part $P_0$ increases monotonically with hole doping. In fact, the lower temperature data in the SM~\cite{SM} supports that the SC instability for single-layer model is mainly controlled by $P_\Gamma$. 

Provided that $P_\Gamma$ of IL in the trilayer model (red solid) is smaller than the single-layer model (gray solid), the $d$-wave pairing of trilayer model hosted dominantly in the IL as illustrated in Fig.~\ref{BSE}(a) should yield a lower $T_c$ than that of the single-layer model. This expectation apparently contradicts Fig.~\ref{Tc}, which implies that the OLs, having a comparable $P_\Gamma$ (blue solid), is essential to enhance the SC instability of the IL through a proximity effect. In other words, the interplay between the IL and OL in the the trilayer model is distinct from its single-layer counterpart in terms of the mechanism of SC enhancement. 

Furthermore, Fig.~\ref{PT} provides more insights on the $T_c$ plateau. As $\delta_\mathrm{avg}$ increases from 0.1 to 0.2, $P_\Gamma$ of the OL decreases while that of the IL increases until its saturation at $\delta_\mathrm{avg} = 0.125$, from which the $\delta_I$ is nearly constant with further doping. The $T_c$ plateau over $\delta_\mathrm{avg} = 0.1$ to 0.175 thus results from the interplay between the IL and the OL, and it persists until $P_\Gamma$ of the OL becomes too small for the OL to promote SC instability in the IL. Owing to the numerical sign problem, we cannot testify the complementary picture, in which the $T_c$ plateau arises from effective gaps that take turns to dominate over different doping ranges~\cite{WYY}. 

\begin{figure}[t]
\psfig{figure=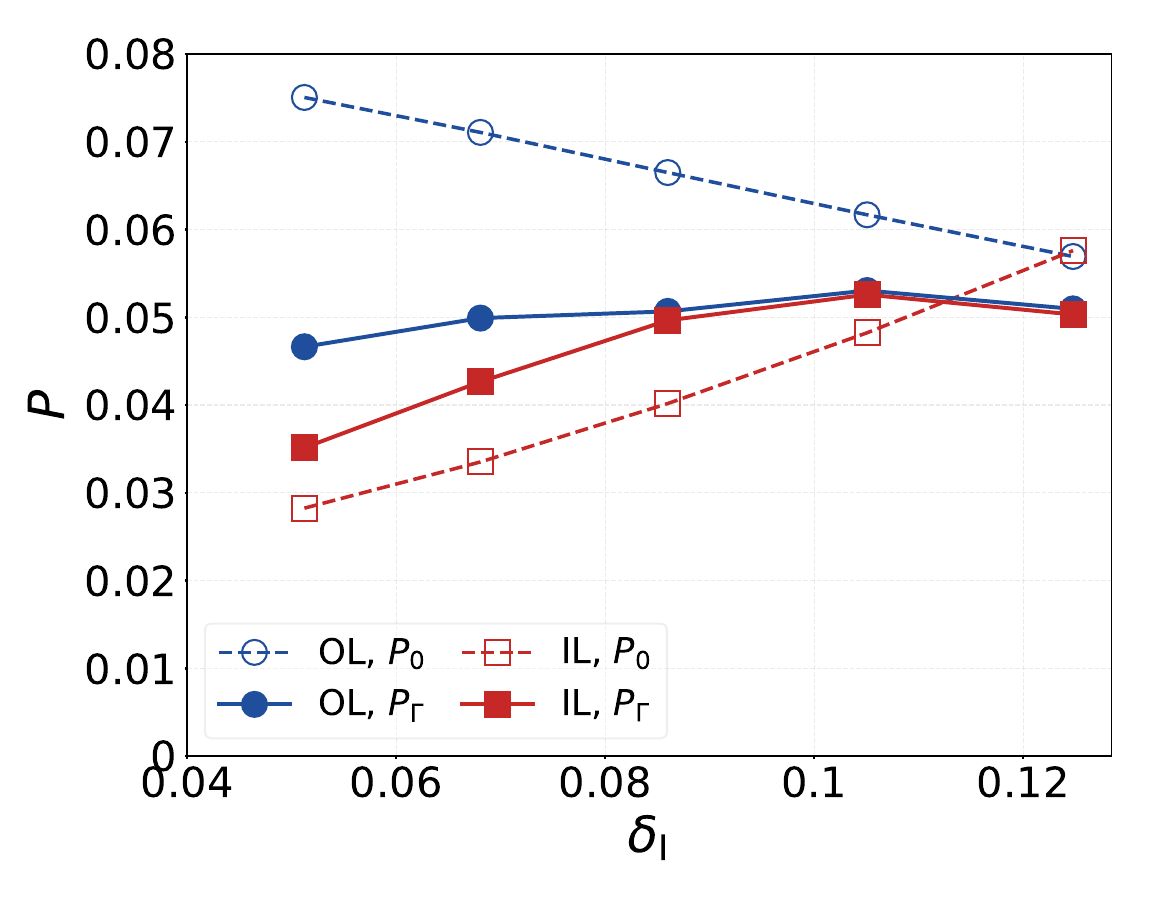,width=0.48\textwidth,clip}
\caption{Akin to Fig.~\ref{PT}, but the dependence of $P_0$ and $P_\Gamma$ on the hole doping of the IL ($\delta_\mathrm{I}$) tuned by $e_I$ at fixed $\delta_\mathrm{avg}=0.125$ and $T/t=0.06$.}
\label{fig5}
\end{figure}

In addition, more evidence on the interplay between IL and OL are presented in Fig.~\ref{fig5}. The nearly constant $P_\Gamma$ of the OL and the dome-shaped dependence of $P_\Gamma$ in the IL on $\delta_\mathrm{I}$ together account for the dome of $T_c$ versus $\delta_I$ at fixed $\delta_\mathrm{avg} = 0.125$ shown in Fig.~\ref{phase}, which indicates that the $T_c$ is mainly determined by the $P_\Gamma$ of the IL while the OL plays the role of enhancement.

\textbf{\textit{Summary and outlook.}}
Motivated by the $T_c$ plateau reported in the Bi-2223 cuprate~\cite{BiSrCaCuO2,BiSrCaCuO,BiSrCaCuO3,piriou,ZhouXJ}, we have studied the imbalanced trilayer Hubbard model at a series of hole-doping levels using dynamical cluster quantum Monte Carlo calculations combined with the Bethe-Salpeter equation, focusing on how $T_c$ depends on the hole distribution between the IL and the OL. Our exploration reveal the emergence of a $T_c$ plateau for average hole doping from $\delta_\mathrm{avg} = 0.1$ to 0.175, with $T_c$ exceeding the optimal $T_c$ of the single-layer model. 

Moreover, considering that the $T_c$ normally exhibits a dome-like dependence on hole doping in the cuprates while Bi-2223 instead hosts a $T_c$ plateau extending from optimal doping into the overdoped regime, our results suggest that whether an optimal hole distribution can be accessed in the overdoped regime may be crucial to the realization of $T_c$ plateau in Bi-2223 while other cuprates' $T_c$ in the overdoped regime might be enhanced via more delicate tuning of the hole distribution between IL and OL.

Using the layer-resolved $d$-wave pair-field susceptibility, we suggest that the interplay between the IL and the OL enhances the SC instability in the IL through the proximity effect and thereby keeps $T_c$ constant in the overdoped regime. We further emphasize that the SC instability is controlled mainly by the underdoped IL, while the overdoped OL plays a supplementary role in enhancing $T_c$. 

\textbf{\textit{Acknowledgment.}} We acknowledge the support of the National Natural Science Foundation of China (Grant No.12174278) and State Key Laboratory of Surface Physics and Department of Physics in Fudan University (Grant No.KF2025\_12). 

\bibliography{main.bib}

\end{document}


\title{Supplementary materials to ``Emergence of a superconducting $T_c$ plateau in imbalanced trilayer Hubbard model"}

\author{Xingfu Cai}
\affiliation{Institute for Quantum Science, School of Physical Science and Technology, \\ Soochow University, Suzhou 215006, China}

\author{Xun Liu\,\orcidlink{0009-0000-4906-3078}}
\affiliation{Institute for Quantum Science, School of Physical Science and Technology, \\ Soochow University, Suzhou 215006, China}

\author{Mi Jiang\,\orcidlink{0000-0002-9500-202X}}
\affiliation{Institute for Quantum Science, School of Physical Science and Technology, \\ Soochow University, Suzhou 215006, China}
\affiliation{State Key Laboratory of Surface Physics and Department of Physics, Fudan University, Shanghai 200433, P. R. China}

\maketitle

\subsection{Dynamical cluster approximation (DCA)}

DCA with the continuous-time auxiliary-field (CT-AUX) quantum Monte Carlo (QMC) cluster solver~\cite{Hettler98,Maier05,code,GullCTAUX} is employed to numerically solve the imbalanced trilayer model.
As a celebrated quantum many-body numerical method, the DCA evaluates various physical observables in the thermodynamic limit by mapping the bulk lattice problem onto a finite cluster embedded in a mean-field bath in a self-consistent manner~\cite{Hettler98,Maier05}, which is realized by the convergence between the cluster and coarse-grained (averaged over a patch of the Brillouin zone around a specific cluster momentum $\mathbf{K}$) single-particle Green's functions. 
In particular, the short-range interactions within the cluster are treated exactly with various numerical techniques, e.g. CT-AUX~\cite{GullCTAUX} used in the present study; while the longer-ranged physics is approximated by a mean field hybridized with the cluster. Therefore, increasing the cluster size systematically approaches the exact result in the thermodynamic limit. 
The finite cluster size essentially approximates the whole Brillouin zone by a discrete set of $\mathbf{K}$ points so that the self-energy $\Sigma(\mathbf{K},i\omega_n)$ is a constant function within the patch around a particular $\mathbf{K}$ and a step function in the whole Brillouin zone.
Generically, the quantum embedding methods including DCA have better minus sign problem than the finite-size QMC simulations because of the hosting mean field.
We refer to Ref.~\cite{Maier05} for more discussions on DCA technique and its insight on the strongly correlated electronic systems.

Our calculations were conducted with $N_c=24(=3\times8)$-site DCA cluster to incorporate the momentum space resolution including nodal $\mathbf{K}= (\pi/2,\pi/2)$ and antinodal $\mathbf{K} = (\pi,0)$ directions.



\subsection{Bethe-Salpeter equation (BSE)}

The superconducting (SC) properties can be studied by solving the Bethe-Salpeter equation (BSE) in its eigenvalue form in the particle-particle channel~\cite{Maier2006,scalapino2007numerical}
\begin{align} \label{BSE}
-\frac{T}{N_c}\sum_{K'}
\Gamma^{pp}(K,K')
\bar{\chi}_0^{pp}(K')\phi_\alpha(K') =\lambda_\alpha(T) \phi_\alpha(K)
\end{align}
where $\Gamma^{pp}(K,K')$ denotes the irreducible particle-particle vertex of the effective cluster problem, with $K=(\mathbf{K}, i\omega_n)$ combining the cluster momenta $\mathbf{K}$ and Matsubara frequencies $\omega_n=(2n+1)\pi T$, and $\phi_\alpha(K)$ represents the eigenvector obtained by solving the BSE for the pairing symmetry of type $\alpha$.

The coarse-grained bare particle-particle susceptibility
\begin{align}\label{eq:chipp}
	\bar{\chi}^{pp}_0(K) = \frac{N_c}{N}\sum_{k'}G(K+k')G(-K-k')
\end{align}
is obtained via the dressed single-particle Green's function,
\begin{align}
G(k)\equiv G({\bf k},i\omega_n) =
[i\omega_n+\mu-\varepsilon_{\bf k}-\Sigma({\bf K},i\omega_n)]^{-1}
\end{align}
where $\mathbf{k}$ belongs to the DCA patch surrounding the cluster momentum $\mathbf{K}$. with the chemical potential $\mu$, the dispersion $\varepsilon_\mathbf{k}$ and $\Sigma({\mathbf K},i\omega_n)$ the cluster self-energy. In practice, we calculate 32 or more discrete points for both the positive and negative fermionic Matsubara frequency $\omega_n=(2n+1)\pi T$ mesh for measuring the two-particle Green's functions and irreducible vertices. Therefore, the BSE Eq.~\eqref{BSE} reduces to an eigenvalue problem of a matrix of size (64$N_c)\times($64$N_c$). 

The pairing operator is defined as
\begin{align}
\Delta_\alpha^{\dagger} &= \frac{1}{\sqrt{N}} \sum_{\mathbf{K}} g_\alpha(\mathbf{K}) c_{\mathbf{K}}^\dagger c_{-\mathbf{K}}^\dagger
\end{align}
Here, $\alpha$ denotes the pairing symmetry and the $d$-wave is represented by the form factors $g_{d}(\mathbf{K})$=$\cos \mathrm{K_x}-\cos\mathrm{K_y}$.

We analyze the temperature evolution of the BSE eigenvalue $\lambda_\alpha(T)$ ($\alpha=d$) focusing on the $d$-wave pairing. The observation of BCS-like logarithmic temperature dependence would indicate behavior analogous to that observed in the $d$-wave SC phase of the conventional single-band Hubbard model in the overdoped regime~\cite{Maier2019,eigenlog}. Conversely, the emergence of linear or exponential temperature dependence would suggest non-BCS pairing fluctuations, similar to those characteristic of the pseudogap regime in the single-band model~\cite{Maier2016,Maier2019}.
\begin{figure}
\psfig{figure=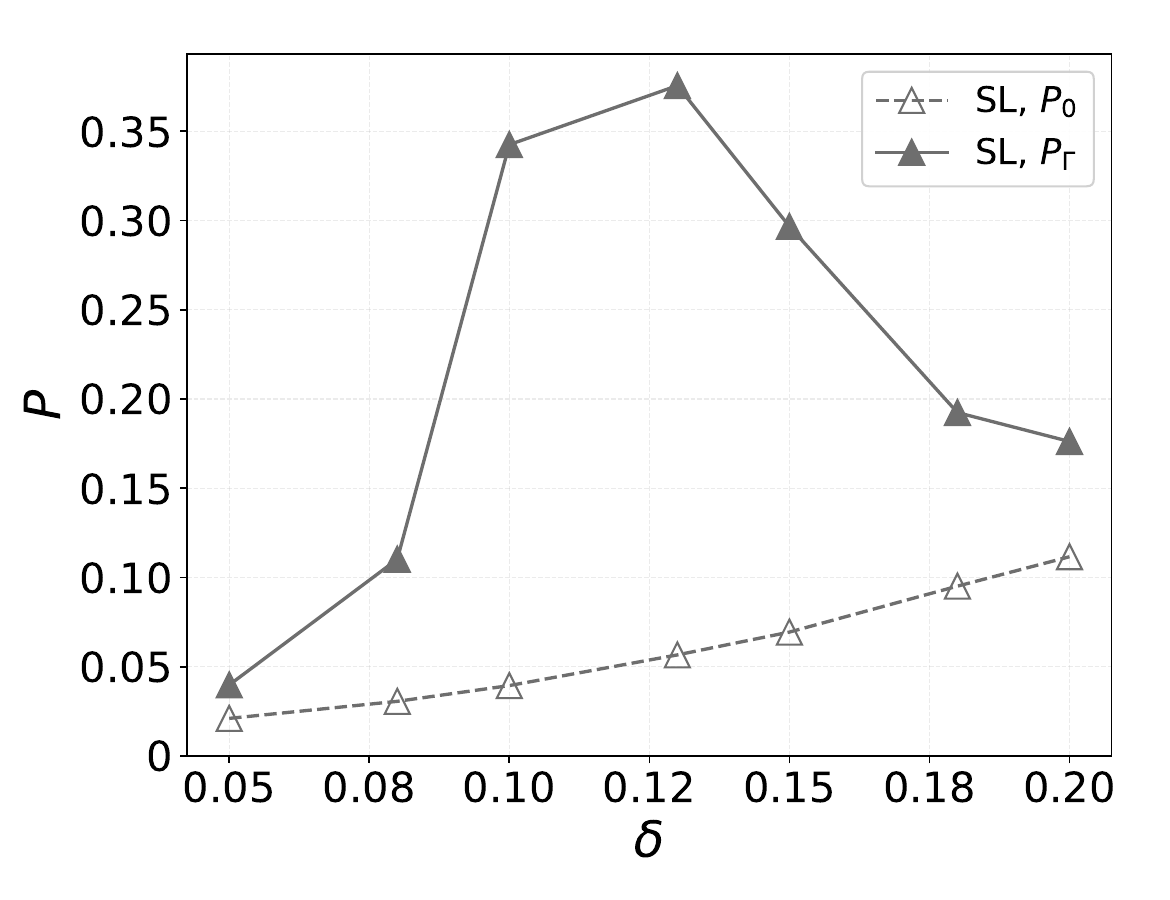,width=0.45\textwidth,clip}
\caption{Doping dependence of the $P_0$ (dashed line) and $P_\Gamma$ (solid line) parts of the $d$-wave pairing susceptibility for the single-layer (SL) model at $T/t=0.03$.}
\label{s1}
\end{figure}

\begin{figure*}[t]
\psfig{figure=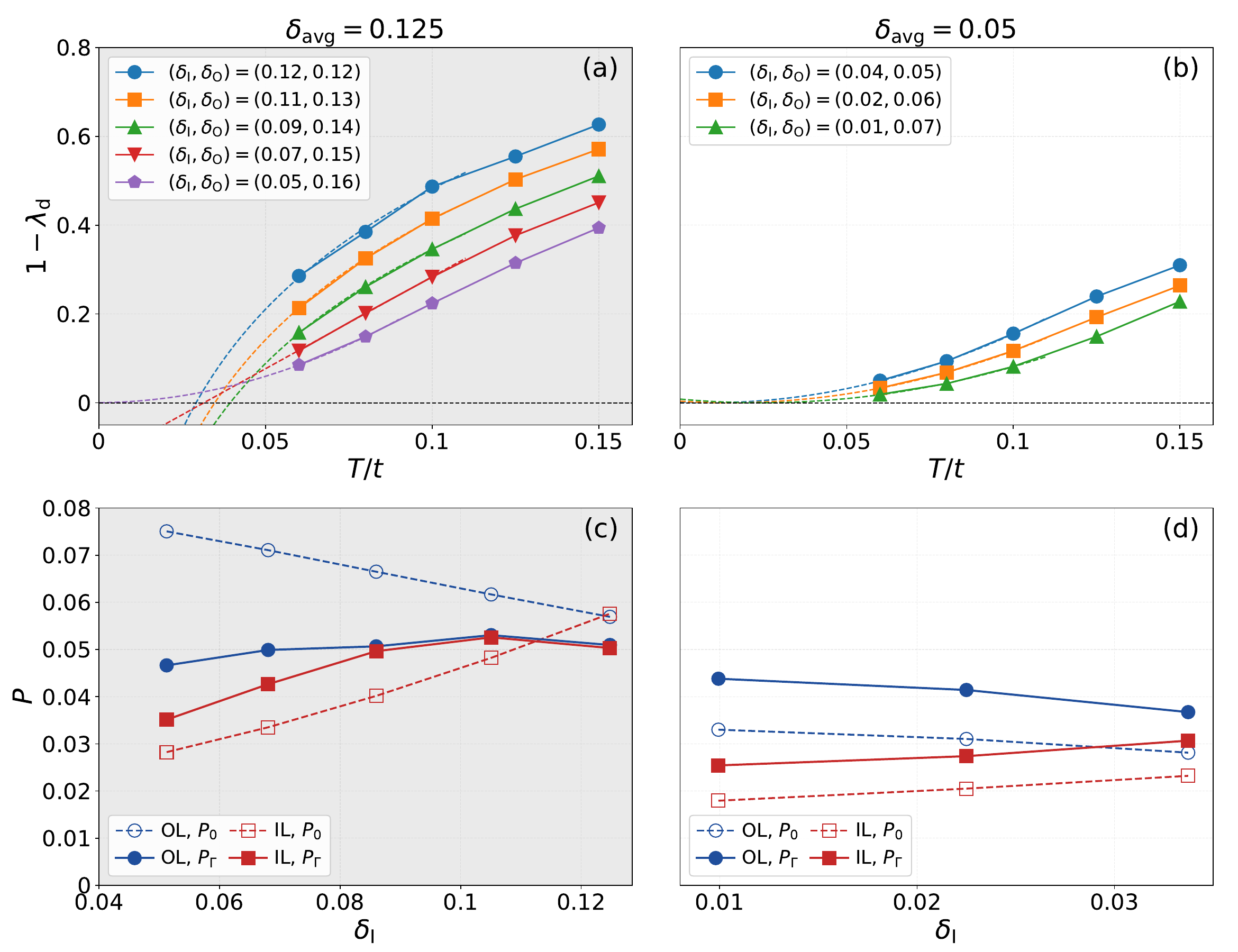,width=0.9\textwidth,clip}
\caption{(a) Temperature dependence of the eigenvalues $1-\lambda_d(T)$ for several hole distributions at fixed $\delta_\mathrm{avg} = 0.125$ and (b) $\delta_\mathrm{avg} = 0.05$. (c) The dependence of $P_0$ and $P_\Gamma$ on the hole doping of the IL ($\delta_\mathrm{I}$) tuned by $e_I$ at $\delta_\mathrm{avg}=0.125$ and (d) $\delta_\mathrm{avg}=0.05$.}
\label{s2}
\end{figure*}

\subsection{$d$-wave pair-field susceptibility}

Following the usual DCA formalism~\cite{Hettler98,Maier05,code,GullCTAUX}, the $d$-wave pair-field susceptibility is defined as
\begin{align}
P(T)&=\frac{T^2}{N^2_c}\sum_{KK'll'}g_d(\mathbf{K})\bar{G}^{pp}_{lll'l'}(K,K')g_d(\mathbf{K'})
\end{align}

where $\bar{G}^{pp}_{lll'l'}(K,K')$ is the coarse-grained four-point two-particle Green's function for the layer components ($lll'l'$), so that we can decompose the pair-field susceptibility into two layer-resolved components corresponding to the layer components for inner layer (IL, $P^I$) and outer layer (OL, $P^O$)~\cite{WW2015,wyp} to examine their respective roles in $d$-wave pairing. The coarse-grained four-point two-particle Green's function can be evaluated by the BSE

\begin{align}
\bar{G}^{pp}&_{lll'l'}(K,K')= \notag \\
&\bar{G}^{pp,0}_{lll'l'}(K,K')\delta_{K,K'}+\bar{G}^{pp,\Gamma}_{lll'l'}(K,K')
\end{align}

Thus, we define the non-interacting and interacting parts as~\cite{wyp}
\begin{align}
P^{I/O}_0(T)&=\frac{T^2}{N^2_c}\sum_{K,K'}\delta_{K,K'} \notag \\
&\sum_{ll'}g_d(\mathbf{K})\bar{G}^{pp,0}_{lll'l'}(K,K')g_d(\mathbf{K'})\\
P^{I/O}_\Gamma(T)&=\frac{T^2}{N^2_c}\sum_{K,K'} \notag\\
&\sum_{ll'}g_d(\mathbf{K})\bar{G}^{pp,\Gamma}_{lll'l'}(K,K')g_d(\mathbf{K'})
\end{align}

In fact, the non-interacting part $P^{I/O}_0(T)$ is the coarse-grained bare particle-particle susceptibility as defined in Eq.(2). The more important interacting part $P^{I/O}_\Gamma(T)$ can be obtained as
\begin{align}
\bar{G}^{pp,\Gamma}&_{lll'l'}(K,K')=  \notag \\
&\frac{T}{N_c}\sum_{K,K'}\sum_{l_1l_2l_3l_4}\bar{G}^{pp,0}_{lll_1l_2}(K,K') \notag\\
&\times\Gamma_{l_1l_2l_3l_4}(K,K')\bar{G}^{pp,0}_{l_3l_4l'l'}(K,K')
\end{align}
where $\Gamma_{l_1l_2l_3l_4}(K,K')$ is the reducible four-point vertex~\cite{maier2001}.

\subsection{SC instability in single-layer model}

In the main text, we show results at the lowest accessible temperature $T/t = 0.06$ for the imbalanced trilayer model and compare the non-interacting ($P_0$) and interacting ($P_\Gamma$) parts of the $d$-wave pair-field susceptibility with those of the single-layer model. In fact, Fig.~\ref{s1} shows that the doping dependence of $P_\Gamma$ and $P_0$ at the lower temperature $T/t=0.03$ than that at $T/t=0.06$ in the main text. Moreover, lowering the temperature from $T/t=0.06$ to $0.03$ leaves $P_0$ almost unchanged; whereas $P_\Gamma$ greatly exceeds $P_0$, which implies that the SC instability in the single-layer model is predominantly controlled by $P_\Gamma$.

\subsection{Extropolated $T_c$ in the imbalanced trilayer mdoel}

The dome-shaped behavior of $T_c$ in Fig. 1 of the main text follows from the extrapolation of the temperature-dependent eigenvalues $1-\lambda_d(T)$ in Fig.~\ref{s2} (a), as we illustrate here for fixed $\delta_\mathrm{avg}=0.125$. As the hole doping in the IL decreases, the temperature dependence of $1-\lambda_d$ crosses over from logarithmic to linear and finally to exponential in $T$ as indicated for $(\delta_\mathrm{IL},\delta_\mathrm{OL})=(0.05,0.16)$ (purple line). Because of the suppression of the BCS logarithmic divergence in pseudogap regime~\cite{Maier2016}, its exponential temperature dependence indicates that $1-\lambda_d$ remains finite down to $T=0$, and we therefore assign $T_c=0$ to this situation.

As shown in Fig.~\ref{s2} (b), the exponential form becomes more pronounced as the IL is driven further underdoped at $\delta_\mathrm{avg}=0.05$. Since the SC instability is dominated by the IL, the comparison of Figs.~\ref{s2} (c) and (d) shows that $P_\Gamma$ of the IL at $\delta_\mathrm{avg}=0.05$ is systematically smaller than that of $\delta_\mathrm{avg}=0.125$. Besides, $P_\Gamma$ of IL decreases towards underdoped regime, which implies that the three hole distributions for $\delta_\mathrm{avg}=0.05$ result in even lower $T_c$ so that we take $T_c=0$ in the main text.


\clearpage

\bibliography{main}